\documentclass[9pt,twocolumn,twoside]{opticajnl}
\journal{opticajournal} % use for journal or Optica Open submissions

\setboolean{shortarticle}{false}
\usepackage{makecell}
\usepackage{lineno}
\usepackage{ulem}
\title{Tunable nonreciprocal transmission and amplification in a coherently coupled resonator system}

\author[1,2,3,4,*]{Xiaohan Wang}
\author[1,2,3,4,$\dagger$]{Jie Zhao}
\author[5,$\ddagger$]{Jian-Qi Zhang}
\author[1,2,3,4]{Yang Yu}

\affil[1]{National Laboratory of Solid State Microstructures, School of Physics, Nanjing University, Nanjing 210093, China}
\affil[2]{Shishan Laboratory, Nanjing University, Suzhou 215163, China}
\affil[3]{Jiangsu Key Laboratory of Quantum Information Science and Technology, Nanjing University, Suzhou 215163, China}
\affil[4]{Hefei National Laboratory, Hefei, 230088, China}
\affil[5]{State Key Laboratory of Magnetic Resonance and Atomic and Molecular Physics, Wuhan Institute of Physics and Mathematics, Innovation Academy of Precision Measurement Science and Technology, Chinese Academy of Sciences, Wuhan 430071, China}

\affil[*]{These authors contributed equally to this work.}
\affil[$\dagger$]{jiezhao@nju.edu.cn;These authors contributed equally to this work.}
\affil[$\ddagger$]{changjianqi@gmail.com}

\begin{abstract}
Nonreciprocity plays a crucial role in fundamental science and applied technologies. Here, we propose a scheme to achieve tunable nonreciprocal transmission and amplification within a coherently coupled resonator system operating in the linear response regime. This nonreciprocity originates from the interplay between the spatially asymmetric probe ports on the target resonator and a coherent pump field driving a frequency-tunable auxiliary resonator. By modulating the phase and amplitude of this pump field, we can precisely control both the nonreciprocity and the transmission amplification. Furthermore, tuning the frequency of the auxiliary resonator enables us to extend the operational bandwidth of the nonreciprocal response. Our scheme offers a versatile framework for exploring tunable nonreciprocity in linear and coherently coupled physical systems by harnessing the synergistic combination of distinct physical mechanisms.
\end{abstract}

\setboolean{displaycopyright}{false} % Do not include copyright or licensing information in submission.

\begin{document}

\maketitle

\section{Introduction}
Nonreciprocity, which enables directional signal transmission, is of paramount importance in both fundamental science research and technological applications~\cite{Jalas2013NP,Reiskarimian2019IMM,Nassar2020NRM,Asadchy2020PotI,Kord2020PotI,Nagulu2021IJoM,Masui2023IMaWTL,Jiao2026FR}, particularly within the realm of quantum information processing~\cite{Kamal2011NP}. This significance has spurred extensive efforts to engineer nonreciprocal devices across microwave engineering~\cite{Wang2009N,Chapman2017PRX,Bernier2017NC,Peterson2017PRX,Lecocq2017PRA}, optical systems~\cite{Shen2016NP,Miri2017PRA,Sounas2017NP,Ramezani2018PRL,Huang2018PRL,He2026OL,Shen2026ultraP}, acoustic~\cite{Fleury2014S,Walker2018PRL,Nii2025PRL} and phononic~\cite{Wang2018PRLa,Torrent2018PRL} systems. Traditionally, nonreciprocity in these platforms is achieved via a variety of physical mechanisms, including Faraday rotation~\cite{Hogan1953RMP,Kuanr2009APL}, the Sagnac interferometry~\cite{Maayani2018N,Jiao2020PRL}, non-Hermitian physics~\cite{Peng2014NP}, chiral quantum coupling~\cite{Xia2018PRL}, optomechanical interactions~\cite{Shen2016NP,Peterson2017PRX,Miri2017PRA,Malz2018PRL,Yang2020AdP}, the Kerr effect~\cite{Xia2018PRL,Kong2019PRA,Li2020PRR}, reservoir engineering~\cite{Metelmann2015PRX,Fang2017NP,Wang2019PRL,Zhao2020PRAa,Kim2024JoAP,Chen2024APL} and parametric time modulation~\cite{Sounas2017NP}. Despite these advances, the exploration of novel physical mechanisms for achieving nonreciprocity remains a significant challenge, particularly those that can simultaneously deliver strong nonreciprocity and active tunability.

Nonreciprocity in the linear response regime is highly desirable owing to its potential for achieving high isolation, wide operating frequency range, and reduced architectural constraints~\cite{Caloz2018PRA,Shi2015NP}. Current implementations in the linear response regime primarily rely on reservoir engineering strategies~\cite{Metelmann2015PRX,Fang2017NP,Wang2019PRL,Zhao2020PRAa,Kim2024JoAP,Chen2024APL}, particularly dissipative coupling mechanisms~\cite{Wang2019PRL,Zhao2020PRAa,Kim2024JoAP,Chen2024APL}, or specialized physical architectures~\cite{Zhu2020PRA,Zhang2021PRB} to satisfy nonreciprocal conditions. However, the inherently incoherent nature of reservoir engineering strategy, whose coupling strength is intrinsically complex rather than purely real, and the rigidity of static architectures often restrict the flexible control and manipulation of the nonreciprocal response. This underscores the critical need for a novel mechanism capable of enabling effective nonreciprocity within the linear response regime of coherently coupled systems. Despite its fundamental importance, an experimentally feasible demonstration of nonreciprocity in this regime remains, to the best of our knowledge, unexplored. 

In this work, we propose and theoretically demonstrate a novel approach for achieving tunable nonreciprocal transmission and amplification within a coherently coupled resonator system operating in the linear response regime. Our system consists of a target resonator featuring asymmetric port decay rates, which is coherently coupled to a frequency-tunable auxiliary resonator. While this spatial asymmetry induces direction-dependent internal field intensities, it remains inherently insufficient to break reciprocity on its own. To overcome this, we introduce a coherent pump field to the auxiliary resonator, which enables robust nonreciprocal transport. Fundamentally, this nonreciprocal behavior arises from the coherent superposition of the direct probe field and the pump-modulated indirect field transferred from the auxiliary resonator. The resulting phase-sensitive interference breaks the symmetry of transport, enabling robust nonreciprocal transmission and amplification in the linear response regime.

Leveraging this phase-sensitive interference, we theoretically demonstrate that both the direction and the strength of nonreciprocity can be modulated by adjusting the phase and amplitude of the pump field. Under optimal conditions, an ultra-high isolation ratio is achievable in either direction with \textit{in situ} tunability. Crucially, when the pump field amplitude surpasses a threshold (with a given phase), the transmission spectra can exceed 0~dB, exhibiting direction-dependent gain that confirms the nonreciprocal nature of the amplification process. Furthermore, the nonreciprocal frequency window is dynamically reconfigurable by tuning the frequency of the auxiliary resonator, thereby facilitating frequency-tunable operation. Moreover, unlike previous works relying on a single physical effect~\cite{Peterson2018SA,Devaux2019NC,Li2023Prapp,Jiang2024SR,Wang2025NP}, our scheme utilizes the synergistic interplay between the asymmetrical probe ports of the target resonator and the tunable probe-pump interference, each being indispensable for achieving nonreciprocity. Our study establishes a distinct mechanism for nonreciprocity within the linear response regime of coherently coupled systems, providing a novel paradigm for the design of next-generation nonreciprocal devices.

\begin{figure*}[hptb]
    \centering
	\includegraphics[width=\textwidth]{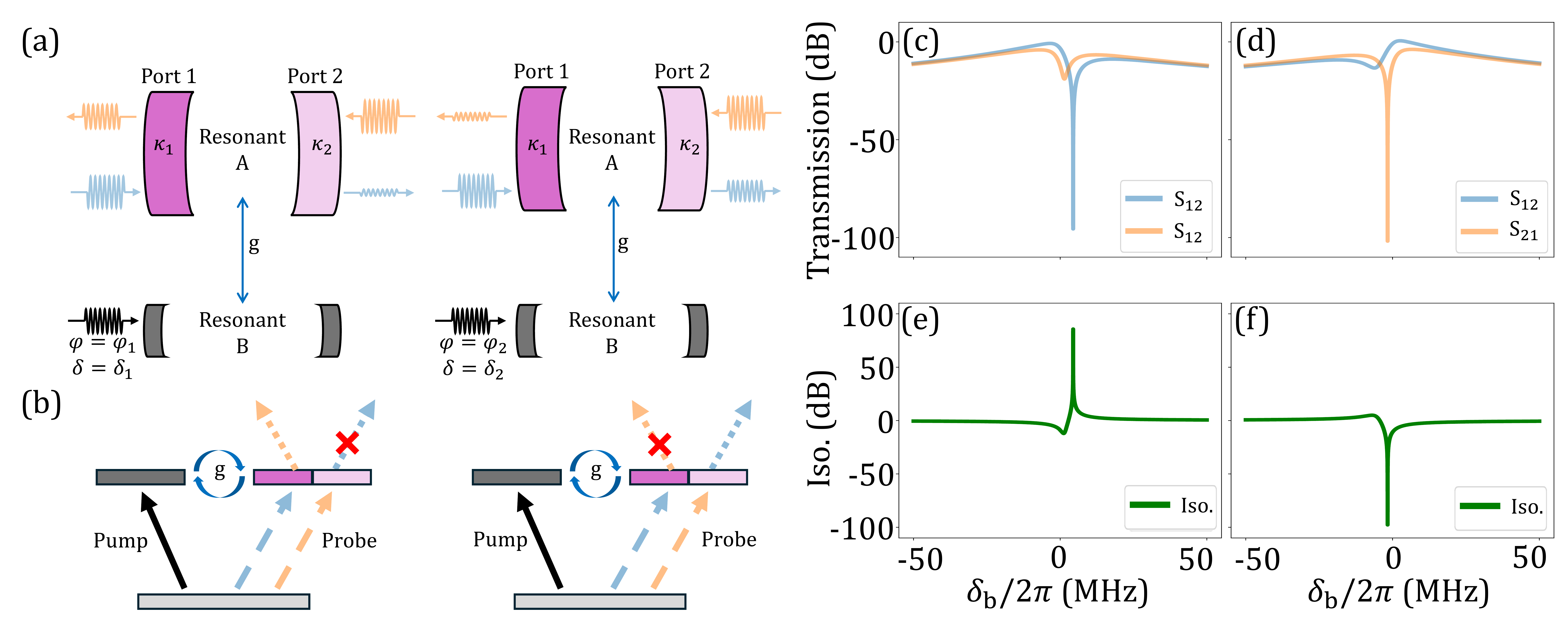}
    \caption{Nonreciprocity mechanism. (a) Schematic of the proposed system. The target resonator (resonator A, deep and light purple blocks), featuring two distinct probe ports that induce nonreciprocity, is coupled to an auxiliary resonator (resonator B, deep gray blocks) with a coupling strength $g$. A pump field is injected into the auxiliary resonator, characterized by the relative phase $\varphi$ and the pump-probe amplitude ratio $\delta$ with respect to the probe field applied to the target resonator. Modulating these parameters enables precise control over the output fields. (b) Corresponding energy-level diagram. (c) Transmission spectra $\mathrm{S}_{12}$ and $\mathrm{S}_{21}$ along with (e) the corresponding isolation ratio for $\delta_1=1.1383$ and $\varphi_1=0.08\pi$, yielding an optimal isolation of 85.70~dB. (d) Transmission spectra $\mathrm{S}_{12}$ and $\mathrm{S}_{21}$ along with (f) the isolation ratio for $\delta_2=1.6016$ and $\varphi_2=0.81\pi$, achieving an optimal isolation of $-97.71$~dB. For panels (c)-(f), the frequency detuning $\delta_\mathrm{b}/2\pi$ spans from $-50$ to 50~MHz under the resonant condition $\omega_\mathrm{a}=\omega_\mathrm{b}$.}
	\label{MF1}
\end{figure*}

\section{Model of nonreciprocity}

The studied system and corresponding energy-level diagram are schematically illustrated in Figs.~\ref{MF1}(a) and \ref{MF1}(b), respectively. The target resonator (resonator A), with resonant frequency $\omega_\mathrm{a}$ and intrinsic dissipation rate $\kappa_\mathrm{ai}$, is coherently coupled to an auxiliary resonator (resonator B) with the resonant frequency $\omega_\mathrm{b}$ and intrinsic dissipation rate $\kappa_\mathrm{bi}$. The frequency of resonator B can be tuned by the applied external field or other methods, as in the case of the Kittel mode of a YIG sphere. The resonator B is driven by a pump field with frequency $\omega_\mathrm{p}$ and amplitude $\varepsilon_\mathrm{b}$, and a probe field with the same frequency $\omega_\mathrm{p}$ and amplitude $\varepsilon_\mathrm{a}$ is injected into one port of the resonator A to manifest the transmission properties. Taking the pump and the probe fields into consideration, the system can be described by the Hamiltonian under the rotating-wave and Markovian approximations($\hbar=1$)~\cite{Collett1984PRA,Walls1995quantum}

\begin{equation}
\begin{aligned}
    \hat{H}&=\hat{H}_0+\hat{H}_{\mathrm{pa}}+\hat{H}_{\mathrm{db}},\\        \hat{H}_0&=\omega_\mathrm{a}\hat{a}^\dagger\hat{a}+\omega_\mathrm{b}\hat{b}^\dagger\hat{b}+g(\hat{a}^\dagger\hat{b}+\hat{a}\hat{b}^\dagger),\\
    \hat{H}_{\mathrm{pa}}&=
    \begin{cases}
        \hat{H}_{1}=i\sqrt{\kappa_{1}}\varepsilon_{1}(\hat{a}^\dagger e^{-i\omega_\mathrm{p}t}-H.c.),\\
        \hat{H}_{2}=i\sqrt{\kappa_{2}}\varepsilon_{2}(\hat{a}^\dagger e^{-i\omega_\mathrm{p}t}-H.c.),
    \end{cases}\\
    \hat{H}_{\mathrm{db}}&=i\sqrt{\kappa_\mathrm{d}}\varepsilon_\mathrm{b}(\hat{b}^\dagger e^{-i\omega_\mathrm{p}t-i\varphi}-H.c.).\\
\end{aligned}\label{ME1}
\end{equation}

\noindent Here, the operators $\hat{a}\ (\hat{a}^\dagger)$ and $\hat{b}\ (\hat{b}^\dagger)$ denote the annihilation (creation) operators for resonators A and B, respectively. The first term, $\hat{H}_0$, represents the free Hamiltonian, where $g$ is the coupling strength between two resonators and significantly smaller than resonant frequencies (i.e., $\omega_{a,b}\gg g$). The second term, $\hat{H}_{\mathrm{pa}}$, comprises two components: $\hat{H}_1$ and $\hat{H}_2$. Each $\hat{H}_{j}$ ($j=1,\ 2$) describes a probe field applied to resonator A via Port $j$, characterized by an external dissipation rate $\kappa_{j}$. The third term, $\hat{H}_{\mathrm{db}}$, represents the pump field applied to resonator B with an external dissipation rate $\kappa_\mathrm{d}$. This pump field maintains a relative phase $\varphi$ with respect to the probe field.

To analyze the transmission spectra and further investigate their nonreciprocity, we employ the Heisenberg-Langevin approach to describe the dynamics of our system. The Langevin equations can be derived in the reference frame rotating at the frequency $\omega_\mathrm{p}$ as follows:

\begin{equation}
\begin{aligned}
    &\frac{d}{dt}\hat{a}=(-i\delta_\mathrm{a}-\frac{\kappa_\mathrm{a}}{2})\hat{a}-ig\hat{b}+\sum\limits_{j=1,2}\sqrt{\kappa_j}\varepsilon_j+\sqrt{\kappa_\mathrm{a}}\hat{a}_\mathrm{in},\\
    &\frac{d}{dt}\hat{b}=(-i\delta_\mathrm{b}-\frac{\kappa_\mathrm{b}}{2})\hat{b}-ig\hat{a}+\sqrt{\kappa_\mathrm{d}}\varepsilon_\mathrm{b} e^{-i\varphi}+\sqrt{\kappa_\mathrm{b}}\hat{b}_\mathrm{in}.
\end{aligned}\label{ME2}
\end{equation}

\noindent Here, $\delta_{\mathrm{a(b)}}=\omega_{\mathrm{a(b)}}-\omega_\mathrm{p}$ is the detuning between resonator A (resonator B) and the probe field, while $\kappa_\mathrm{a}=\kappa_\mathrm{ai}+\kappa_1+\kappa_2$ and $\kappa_\mathrm{b}=\kappa_\mathrm{bi}+\kappa_\mathrm{d}$ denote the total dissipation rates of resonator A and resonator B, respectively. The operators $\hat{a}_\mathrm{in}$ and $\hat{b}_\mathrm{in}$ correspond to the input noise operators of resonator A and resonator B, respectively. Their expectation values vanish, i.e., $\langle\hat{a}_\mathrm{in}\rangle=\langle\hat{b}_\mathrm{in}\rangle=0$. These input noise operators arise from the environments of the two resonators and encompass both quantum noise and thermal noise. Applying the mean-field approximation, each operator can be decomposed into an expectation value and a quantum fluctuation term, expressed as $\hat{a}=\langle\hat{a}\rangle+\delta\hat{a}$ and $\hat{b}=\langle\hat{b}\rangle+\delta\hat{b}$. Substituting these expansions into Eq.~(\ref{ME2}) and neglecting the fluctuation term yields the dynamical equations for the expectation values

\begin{equation}
    \begin{aligned}
        &\frac{d}{dt}\langle\hat{a}\rangle=(-i\delta_\mathrm{a}-\frac{\kappa_\mathrm{a}}{2})\langle\hat{a}\rangle-ig\langle\hat{b}\rangle+\sum\limits_{j=1,2}\sqrt{\kappa_j}\varepsilon_j,\\
        &\frac{d}{dt}\langle\hat{b}\rangle=(-i\delta_\mathrm{b}-\frac{\kappa_\mathrm{b}}{2})\langle\hat{b}\rangle-ig\langle\hat{a}\rangle+\sqrt{\kappa_\mathrm{d}}\varepsilon_\mathrm{b} e^{-i\varphi}.
    \end{aligned}\label{ME3}
\end{equation}

Note that the pump field applied to the auxiliary resonator B is used to activate and tune nonreciprocal transport between the two separate probe ports of resonator A. This pump field does not participate in the measured transport channel but tunes the interference condition of the system. Together with the asymmetric dissipation, this controlled interference gives rise to nonreciprocal two-port transmission, as discussed below.

To examine the transmission properties from Port 1 to Port 2 (Port 2 to Port 1) in the forward (backward) direction, we drive Port 1 (Port 2) with the probe field, i.e., $\varepsilon_1=\varepsilon_\mathrm{a}$ and $\varepsilon_2=0$ ($\varepsilon_1=0$ and $\varepsilon_2=\varepsilon_\mathrm{a}$). In conjunction with the input-output relations $\hat{a}_{j,\mathrm{out}}+\hat{a}_{j,\mathrm{in}}=\sqrt{\kappa_j}\hat{a}~(j=1,2)$, where $\hat{a}_{j,\mathrm{in}}$ and $\hat{a}_{j,\mathrm{out}}$ denote the input and output fields at Port $j$, the transmission coefficients can then be derived by solving the steady-state Langevin equations for the expectation values:

\begin{equation}
    \begin{aligned}
    	\mathrm{T}_{1\rightarrow2}
    	&=\frac{K_\mathrm{b}\sqrt{\kappa_1 \kappa_2}}{K_\mathrm{a}K_\mathrm{b}+g^2}-\frac{ig\sqrt{\kappa_2\kappa_\mathrm{d}}\delta e^{-i\varphi}}{K_\mathrm{a}K_\mathrm{b}+g^2},\\
    	\mathrm{T}_{2\rightarrow1}
    	&=\frac{K_\mathrm{b}\sqrt{\kappa_1 \kappa_2}}{K_\mathrm{a}K_\mathrm{b}+g^2}-\frac{ig\sqrt{\kappa_1\kappa_\mathrm{d}}\delta e^{-i\varphi}}{K_\mathrm{a}K_\mathrm{b}+g^2}.\\
    \end{aligned}\label{ME4}
\end{equation}

\noindent where $\delta=\varepsilon_\mathrm{b}/\varepsilon_\mathrm{a}$ denotes the pump-probe amplitude ratio, and $K_{\mathrm{k}}=i\delta_{\mathrm{k}}+\kappa_{\mathrm{k}}/2$ for $\mathrm{k}=\mathrm{a},\ \mathrm{b}$. Here, $\mathrm{T}_{1\rightarrow2}$ ($\mathrm{T}_{2\rightarrow1}$) represents the transmission coefficient in the forward (backward) direction. As shown in Eq.~(\ref{ME4}), each transmission coefficient comprises two distinct contributions. The first term arises directly from the probe field excitation of resonator A (defined as the direct pathway). In contrast, the second term originates from the pump field applied to resonator B, which is subsequently routed to resonator A via their coherent interaction (defined as the B-to-A pathway). Crucially, the phase and amplitude of the B-to-A pathway can be precisely tuned via $\delta$ and $\varphi$. The coherent superposition of these two pathways yields a phase-sensitive interference that fundamentally drives the observed nonreciprocal transport.

Due to the asymmetric decay rates of resonator A ($\kappa_1$ and $\kappa_2$), the field amplitudes within the B-to-A pathways exhibit a disparity between the two transmission coefficients, whereas those in the direct pathway remain identical. This imbalance leads to unequal transmission coefficients, resulting in nonreciprocal transmission between Port 1 and Port 2. Such nonreciprocity can be directly manifested in the forward ($\mathrm{S}_{21}=20\lg\lvert \mathrm{T}_{1\rightarrow2}\rvert$) and backward ($\mathrm{S}_{12}=20\lg\lvert \mathrm{T}_{2\rightarrow1}\rvert$) transmission spectra, as illustrated in Figs.~\ref{MF1}(c) and \ref{MF1}(d).

To quantitatively evaluate the nonreciprocity, the isolation ratio is defined as

\begin{equation}
\begin{aligned}
    \text{Iso.}
    &=\mathrm{S}_{21}-\mathrm{S}_{12}=20\lg\lvert \mathrm{T}_{1\rightarrow2}\rvert-20\lg\lvert \mathrm{T}_{2\rightarrow1}\rvert\\
    &=20\lg\lvert\frac{(i\delta_\mathrm{b}+\frac{\kappa_\mathrm{b}}{2})\sqrt{\kappa_{1}\kappa_{2}}-ig\sqrt{\kappa_{2}\kappa_\mathrm{d}}\delta e^{-i\varphi}}{(i\delta_\mathrm{b}+\frac{\kappa_\mathrm{b}}{2})\sqrt{\kappa_{1}\kappa_{2}}-ig\sqrt{\kappa_{1}\kappa_\mathrm{d}}\delta e^{-i\varphi}}\rvert.\\
\end{aligned}\label{ME5}
\end{equation}

\noindent For each given detuning $\delta_\mathrm{b}$, Eq.~(\ref{ME5}) illustrates that the isolation ratio is fundamentally dictated by three key parameters: (i) the relative phase $\varphi$, (ii) the pump-probe amplitude ratio $\delta$, and (iii) the decay-rate ratio $\kappa_1/\kappa_2$, which quantifies the inherent asymmetry between the probe ports. This multi-parameter dependence endows the nonreciprocal response with exceptional tunability. In particular, this mechanism facilitates on-demand \textit{in situ} control of the nonreciprocal response via the dynamic modulation of the phase $\varphi$ and the pump-probe amplitude ratio $\delta$. These results clearly demonstrate that, unlike conventional systems that rely on a single physical origin~\cite{Peterson2018SA,Devaux2019NC,Li2023Prapp,Jiang2024SR,Wang2025NP}, nonreciprocity in our architecture is fundamentally rooted in the interplay between asymmetric dissipation and coherent interference, neither of which is sufficient on its own. This synergistic mechanism represents a distinct route to nonreciprocity.

With $\mathrm{Iso.}=0$, the transmission spectra in forward and backward directions are equal, signifying reciprocal transmission between two probe ports. In contrast, nonreciprocity arises when $\text{Iso.}\neq0$, leading to distinct transmission spectra. A positive isolation ratio ($\text{Iso.}>0$) means the signal is transmitted more efficiently from Port 1 to Port 2, while a negative isolation ratio ($\text{Iso.}<0$) indicates stronger transmission from Port 2 to Port 1. However, as shown in Figs.~\ref{MF1}(e) and \ref{MF1}(f), for a given frequency range, we may obtain positive and negative isolation ratio values at different frequencies. Therefore, we define the optimal isolation ratio as

\begin{equation}
    \rm Iso._{opt}=
    \begin{cases}
        \mathrm{Iso}._{\max} , \lvert\mathrm{Iso}._{\max}\rvert>\lvert\mathrm{Iso}._{\min}\rvert,\\
        \mathrm{Iso}._{\min} , \lvert\mathrm{Iso}._{\max}\rvert<\lvert\mathrm{Iso}._{\min}\rvert,
    \end{cases}\label{ME6}
\end{equation}

\noindent to quantify the maximum nonreciprocity strength and the corresponding transmission direction of our system within a given frequency range of the input fields, where $\mathrm{Iso}._{\max}$ and $\mathrm{Iso}._{\min}$ are the maximum and minimum isolation ratios in this interval, respectively.

Drawing on recent experimental advances, the cavity-magnon system serves as a highly suitable platform for implementing our theoretical model. Specifically, a three-dimensional (3D) microwave cavity (representing resonator A) can achieve strong and coherent coupling with the collective spin excitations (magnons, representing resonator B) of a yttrium iron garnet (YIG) sphere through the magnetic dipole interaction~\cite{Goryachev2014PRApplied,Zhang2014PRL,Tabuchi2014PRL,zhang2015npj,Zhao2020PRA,Zhao2021PRA}. Furthermore, the magnon frequency is dynamically tunable by varying the magnitude of the externally applied magnetic field. Here, we adopt the experimentally feasible parameters~\cite{Zhao2020PRA,Zhao2021PRA} for our theoretical analysis unless otherwise specified: $\omega_\mathrm{a}/2\pi=8.25~\mathrm{GHz}$, $\kappa_\mathrm{ai}/2\pi=1.4~\mathrm{MHz}$, $\kappa_1/2\pi=45.5~\mathrm{MHz}$, $\kappa_{2}/2\pi=4.5~\mathrm{MHz}$, $\kappa_\mathrm{bi}/2\pi=1.14~\mathrm{MHz}$, $\kappa_\mathrm{d}/2\pi=1.13~\mathrm{MHz}$, $g/2\pi=8~\mathrm{MHz}$.

\begin{figure}[hptb]
	\centering
	\includegraphics[width=0.5\textwidth]{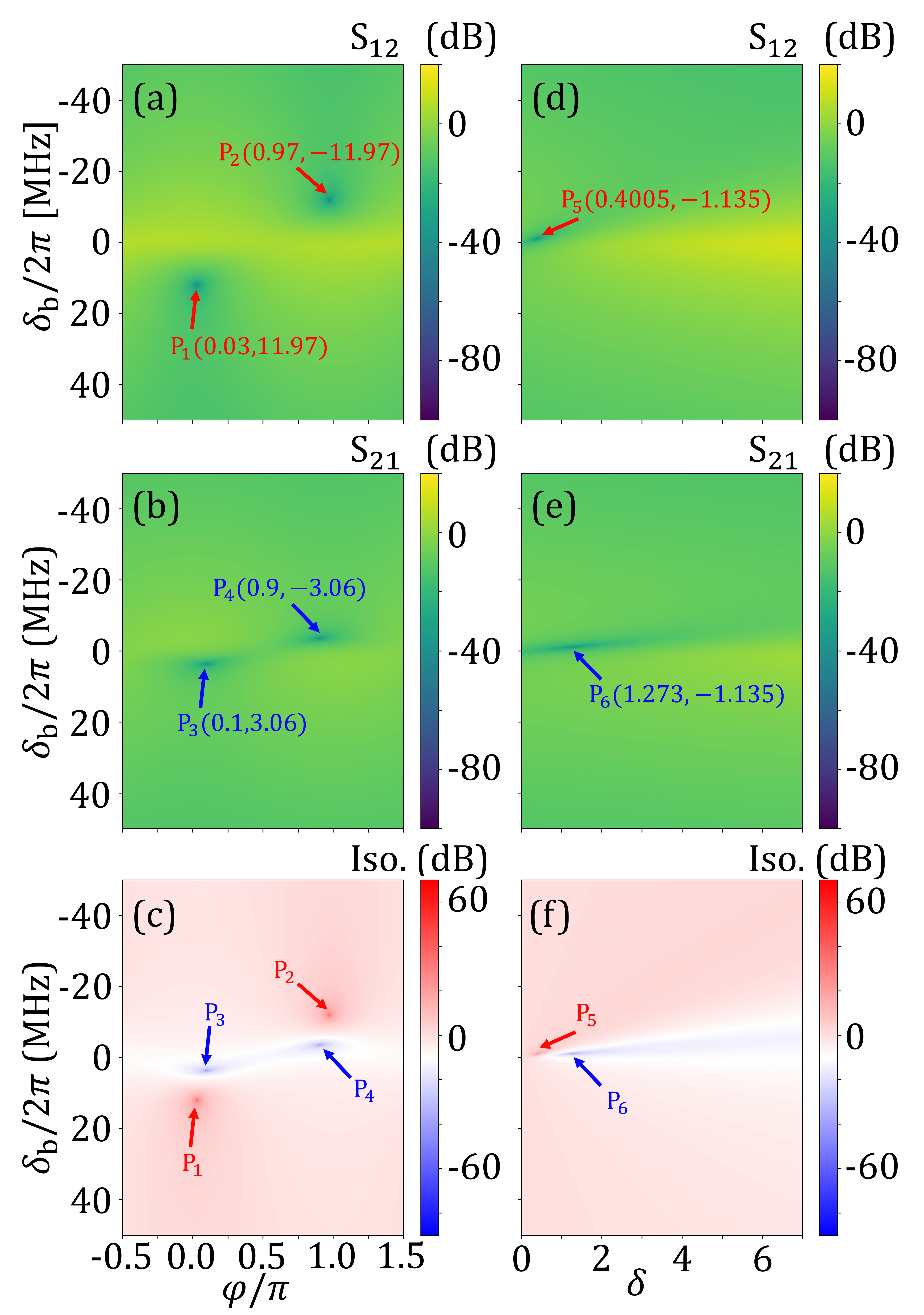}
    \caption{Transmission spectra and isolation ratio under the resonant condition $\omega_\mathrm{a}/2\pi=\omega_\mathrm{b}/2\pi$. (a) $\mathrm{S}_{12}$, (b) $\mathrm{S}_{21}$, and (c) the isolation ratio as functions of the frequency detuning $\delta_\mathrm{b}/2\pi$ ranging from -50 to 50~MHz and the relative phase $\varphi$ ranging from $-0.5\pi$ to $1.5\pi$ for a fixed $\delta=3$. (d) $\mathrm{S}_{12}$, (e) $\mathrm{S}_{21}$, and (f) the isolation ratio as functions of the frequency detuning $\delta_\mathrm{b}/2\pi$ ranging from -50 to 50~MHz and the pump-probe amplitude ratio $\delta$ ranging from 0 to 7 for a fixed $\varphi=0.75\pi$. At points $\mathrm{P_1}$, $\mathrm{P_2}$, and $\mathrm{P_5}$, $\mathrm{S}_{12}$ reaches its minima, corresponding to the maxima of the isolation ratio. Conversely, at points $\mathrm{P_3}$, $\mathrm{P_4}$, and $\mathrm{P_6}$, $\mathrm{S}_{21}$ reaches its minima, corresponding to the minima of the isolation ratio.}
	\label{MF2}
\end{figure}

\section{Nonreciprocity tunability}

As analytically established, we can actively control the nonreciprocity by adjusting the relative phase $\varphi$ and the pump-probe amplitude ratio $\delta$ of the pump field, as well as the decay-rate ratio $\kappa_1/\kappa_2$. Here, we systematically investigate the dependence of the nonreciprocal response on these three parameters to explicitly demonstrate the active tunability of our scheme. For subsequent numerical analyses, we focus on the resonant regime where the two resonators are frequency-matched, i.e., $\omega_\mathrm{a}=\omega_\mathrm{b}$.

\subsection{The pump field}

The relative phase $\varphi$ and the pump-probe amplitude ratio $\delta$ of the pump field can be actively tuned \textit{in situ} via electrical or optical techniques, allowing for real-time modulation of the nonreciprocal response in the coupled resonator system. In the following, we investigate how these two control parameters govern the resulting nonreciprocity.

We first fix the pump-probe amplitude ratio at $\delta=3$ to examine how the relative phase $\varphi$ modulates the transmission spectra and isolation ratios. As indicated by Eq.~(\ref{ME4}), varying $\varphi$ directly modifies the interference results between the direct and the B-to-A pathways. This coherent interplay is distinctly reflected in the evolution of the transmission spectra. As shown in Figs.~\ref{MF2}(a) and \ref{MF2}(b), the transmission spectra $\mathrm{S}_{12}$ and $\mathrm{S}_{21}$ evolve dynamically as $\varphi$ is varied. Specifically, we observe that $\mathrm{S}_{12}$ drops to a minimum value of -77.02~dB at points $\mathrm{P_1}$ and $\mathrm{P_2}$. Conversely, the minimum value for $\mathrm{S}_{21}$ (-71.51~dB) occurs at points $\mathrm{P_3}$ and $\mathrm{P_4}$. These results demonstrate that the relative phase directly modulates the transmission spectra $\mathrm{S}_{12}$ and $\mathrm{S}_{21}$, thereby dictating the magnitude of the isolation ratio. As mapped in Fig.~\ref{MF2}(c), the maximum isolation ratio of 68.21~dB coincides exactly with the minima of $\mathrm{S}_{12}$, whereas the minimum isolation ratio of -70.96~dB aligns with the minima of $\mathrm{S}_{21}$. Consequently, $\varphi$ not only dictates the direction and strength of the nonreciprocity but also determines the specific detuning $\delta_\mathrm{b}$ required to achieve isolation ratios for a given pump-probe amplitude ratio. Furthermore, both the transmission spectra and the isolation ratio exhibit a rigorous symmetry with respect to $\delta_\mathrm{b}=0$ and $\varphi=0.5\pi$.

Next, we examine the influence of the pump-probe amplitude ratio $\delta$ on the transmission spectra and isolation ratios
by setting the relative phase at $\varphi=0.75\pi$. In the absence of the pump field ($\delta=0$), the B-to-A pathway strictly vanishes in Eq.~(\ref{ME4}), confirming reciprocal transmission between Port 1 and Port 2. However, as $\delta$ increases, a pronounced divergence between the transmission spectra $\mathrm{S}_{12}$ and $\mathrm{S}_{21}$ emerges, signaling the onset of nonreciprocity, as illustrated in Figs.~\ref{MF2}(d) and \ref{MF2}(e). Specifically, $\mathrm{S}_{12}$ reaches a minimum value of -84.06~dB at point $\mathrm{P_5}$, whereas $\mathrm{S}_{21}$ attains a minimum value of -89.84~dB at point $\mathrm{P_6}$. Strikingly, both transmission minima occur at the exact same detuning. Based on these results, Fig.~\ref{MF2}(f) presents the corresponding isolation ratios for $\varphi=0.75\pi$. We find that the isolation ratio attains a maximum of $68.29$~dB and a minimum of $-84.11$~dB, which exactly coincide with the parameter sets where $\mathrm{S}_{12}$ and $\mathrm{S}_{21}$ are minimized.

\begin{figure}[hptb]
    \centering
    \includegraphics[width=0.5\textwidth]{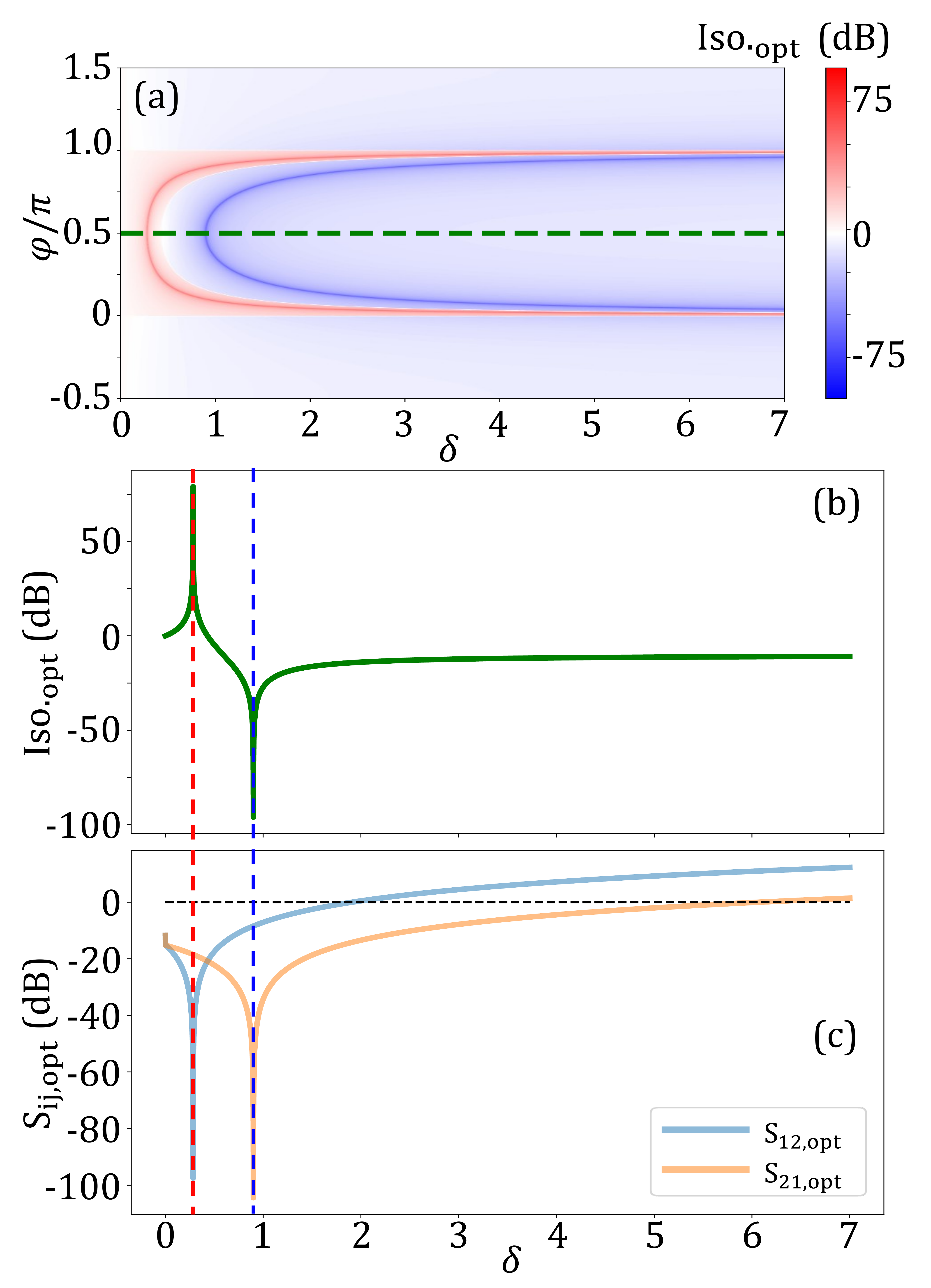}
    \caption{(a) The optimal isolation ratio as a function of relative phase $\varphi \in [-0.5\pi, 1.5\pi]$ and pump-probe amplitude ratio $\delta \in [0, 7]$. The green dashed line indicates $\varphi=0.5\pi$. (b) The optimal isolation ratio and (c) the corresponding transmission spectra $\mathrm{S}_{12,\mathrm{opt}}$ (light blue line) and $\mathrm{S}_{21,\mathrm{opt}}$ (light orange line) versus $\delta$ ranging from 0 to 7 at $\varphi=0.5\pi$. The black dashed line in (c) represents 0~dB. The red and blue dashed lines in panels (b) and (c) denote $\delta=0.283$ and $\delta=0.9$, respectively.}
    \label{MF3}
\end{figure}

The preceding simulations demonstrate that ultra-high isolation ratios can be achieved at specific combinations of the relative phase $\varphi$ and the pump-probe amplitude ratio $\delta$. To investigate the relationship between them and obtain the ultra-high isolation ratios, we map the optimal isolation ratio as a function of these two parameters, as shown in Fig.~\ref{MF3}(a). Remarkably, ultra-high isolation ratios can be achieved in both directions with relative phase in the range of $0<\varphi<\pi$. Without loss of generality, we select $\varphi=0.5\pi$ as a representative case for further analysis. At this phase, perfect destructive interference occurs between the direct and B-to-A pathways, yielding an optimal isolation ratio at $\delta_\mathrm{b}=0$.

For $\varphi=0.5\pi$ and $0\leq\delta\leq7$, the impact of the pump-probe amplitude ratio $\delta$ on the optimal isolation ratio $\rm Iso._{opt}$ and the corresponding transmission spectra ($\rm S_{12,opt}=20\lg|T_{2\rightarrow1,opt}|$ and $\rm S_{21,opt}=20\lg|T_{1\rightarrow2,opt}|$) is illustrated in Figs.~\ref{MF3}(b) and \ref{MF3}(c). Initially, at $\delta = 0$, the system exhibits reciprocal transport with $\rm Iso._{opt} = 0$~dB and $\rm S_{12,opt} = \rm S_{21,opt} = -11.71$~dB. As $\delta$ increases from zero, the evolution of $\rm Iso._{opt}$ can be categorized into three distinct regimes. First, $\rm Iso._{opt}$ rises from 0~dB to a peak of 79.10~dB at $\delta = 0.283$ (the red dashed line). Second, it declines from this maximum to a minimum of $-96.06$ dB at $\delta = 0.9$ (the blue dashed line). Third, the optimal isolation ratio increases again, reaching $-10.88$~dB at $\delta = 7$.

This behavior originates from the destructive interference between the direct and B-to-A pathways, which can be elucidated by combining Eq.~(\ref{ME4}) and Fig.~\ref{MF3}. Notably, an increase in $\delta$ essentially strengthens the contribution of the B-to-A pathway to the transmission coefficients. At $\delta=0$, the B-to-A pathway contributes zero, the system exhibits symmetric transmission with $\rm T_{2\rightarrow1,opt}=\rm T_{1\rightarrow2,opt}$. In the small-$\delta$ regime, the field from the direct pathway dominates both transmission coefficients. Consequently, increasing $\delta$ from zero initially suppresses both $|\rm T_{2\rightarrow1,opt}|$ and $|\rm T_{1\rightarrow2,opt}|$. It is worth noting that $|\rm T_{2\rightarrow1,opt}|$ decreases more rapidly than $|\rm T_{1\rightarrow2,opt}|$ due to the condition $\sqrt{\kappa_1}>\sqrt{\kappa_2}$, thereby facilitating an increase in $\rm Iso._{opt}$ (where $\rm Iso._{opt}>0$). This mechanism allows us to first reach the minimum of $\rm S_{12,opt}$ ($-97.55$~dB) at $\delta=0.283$, corresponding to the maximum of $\rm Iso._{opt}$. Beyond this point, the contribution of the B-to-A pathway becomes dominant in $|\rm T_{2\rightarrow1,opt}|$, causing it to grow with $\delta$ while $|\rm T_{1\rightarrow2,opt}|$ continues to decline. This disparate behavior results in $\rm Iso._{opt}$ decreasing from positive to negative values until $\delta = 0.9$, where $\rm S_{21,opt}$ reaches its minimum of $-104.47$~dB, marking the minimum of $\rm Iso._{opt}$. For even larger values of $\delta$, the fields from the B-to-A pathway dominates both transmission coefficients, causing them both to increase with $\delta$. Here, $|\rm T_{2\rightarrow1,opt}|$ again increases more rapidly than $|\rm T_{1\rightarrow2,opt}|$ due to the condition $\sqrt{\kappa_1}>\sqrt{\kappa_2}$. Consequently, $\rm Iso._{opt}$ grows with $\delta$ while remaining negative for all $\delta > 0.9$. In the large-$\delta$ limit, the contribution from the direct pathway becomes negligible, and $\rm Iso._{opt}$ asymptotically approaches $20\lg\sqrt{\kappa_2/\kappa_1}$, which corresponds to $-10.05$~dB in our system. 

As established above, ultra-high isolation consistently emerges at the specific values of $\varphi$ and $\delta$ where $\mathrm{S}_{12}$ ($\mathrm{S}_{21}$) is minimized. At these exact operating points, the direct and B-to-A pathways undergo near perfect destructively interfere, leading to a near-total suppression of the transmission coefficient $|\mathrm{T}_{2\rightarrow1}|$ ($|\mathrm{T}_{1\rightarrow2}|$), i.e., $|\mathrm{T}_{2\rightarrow1}|\rightarrow0$ ($|\mathrm{T}_{1\rightarrow2}|\rightarrow0$). Fulfilling this condition yields a nonreciprocal response with an ultra-high isolation ratio, as dictated by Eq.~(\ref{ME5}). Consequently, the analytical criteria for achieving such optimal isolation in either direction can be derived by imposing $|\mathrm{T}_{1\rightarrow2}| \neq 0$ alongside $|\mathrm{T}_{2\rightarrow1}| = 0$, or vice versa, a condition that yields an infinite isolation ratio. 

Under these constraints, the coherent interference permits transport strictly in one direction while comprehensively blocking it in the other. The corresponding parametric conditions are given as follows:

\begin{equation}
    \begin{aligned}
         |\mathrm{T}_{2\rightarrow1}|=0,&~\mathrm{when}~\delta\sin\varphi=\frac{\kappa_\mathrm{b}}{2g}\sqrt{\frac{\kappa_2}{\kappa_\mathrm{d}}}~\mathrm{and}~\delta_\mathrm{b}=\frac{\kappa_\mathrm{b}}{2\tan\varphi};\\
         |\mathrm{T}_{1\rightarrow2}|=0,&~\mathrm{when}~\delta\sin\varphi=\frac{\kappa_\mathrm{b}}{2g}\sqrt{\frac{\kappa_1}{\kappa_\mathrm{d}}}~\mathrm{and}~\delta_\mathrm{b}=\frac{\kappa_\mathrm{b}}{2\tan\varphi}.
    \end{aligned}\label{ME7}
\end{equation}

\noindent As illustrated in Eq.~(\ref{ME7}), the inherent non-negativity of the pump-probe amplitude ratio $\delta$ dictates that $\sin\varphi$ must be positive (i.e., $0 < \sin\varphi \leq 1$), which restricts $\varphi$ to the interval $(0, \pi)$. Therefore, achieving an infinite isolation ratio requires $\delta$ to assume a specific value proportional to $\sqrt{\kappa_2}$ (or $\sqrt{\kappa_1}$). Notably, the conditions for infinite forward and backward isolation are satisfied at the exact same detuning $\delta_\mathrm{b}$, which is governed exclusively by the relative phase $\varphi$. 

This unique capability for \textit{in situ} reversible nonreciprocity distinguishes our system from both inherently irreversible topological transport~\cite{Wang2025NP} and conventional pump-direction-dependent nonreciprocal transmission~\cite{Kim2015NP,Dong2015NC,Shen2016NP,Zhang2018NP}. Furthermore, the emergence of exact zero-transmission points permits, in principle, infinite isolation ratios in either the forward or backward direction. This finding parallels the theoretical bounds reported in Refs.~\cite{Yu2009NP,Metelmann2015PRX}.

\subsection{The asymmetry between two probe ports}

\begin{figure}[hptb]
	\centering
	\includegraphics[width=0.5\textwidth]{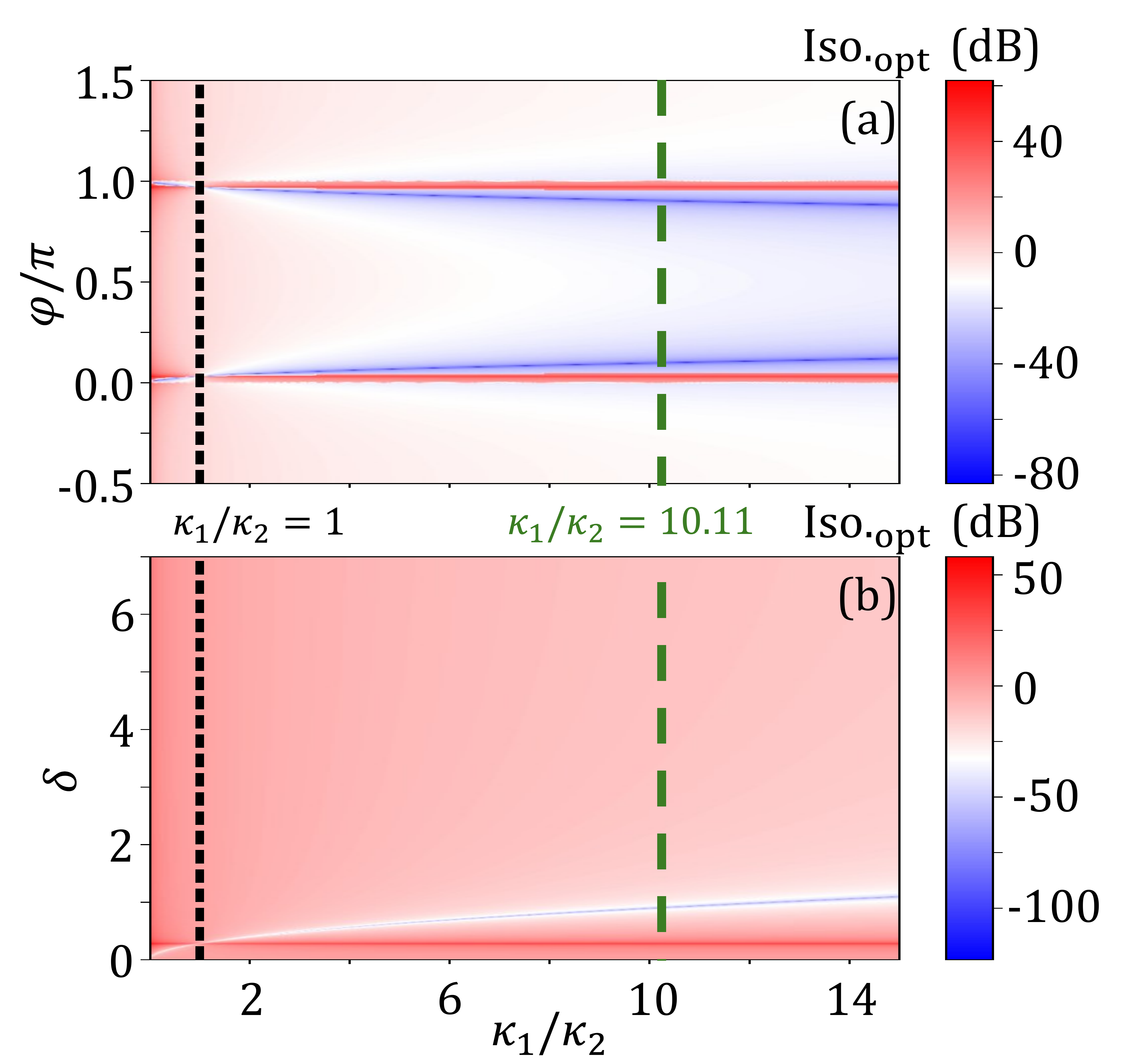}
    \caption{Dependence of the optimal isolation ratio on $\kappa_1/\kappa_2$. The optimal isolation ratio is mapped against $\kappa_1/\kappa_2$ ranging from 0 to 15 and (a) the relative phase $\varphi$ ranging from $-0.5\pi$ to $1.5\pi$ for a fixed $\delta=3$, and (b) the pump-probe amplitude ratio $\delta$ ranging from 0 to 7 for a fixed $\varphi=0.5\pi$. The black dotted lines in (a) and (b) represent $\kappa_1/\kappa_2=1$, and the green dashed lines represent $\kappa_1/\kappa_2=10.11$, which serves as the baseline for our numerical analysis.}
	\label{MF4}
\end{figure}

As dictated by Eq.~(\ref{ME5}), the structural asymmetry between two probe ports also plays a crucial role in determining the isolation ratio. To evaluate this impact without loss of generality, we analyze the evolution of the optimal isolation ratio by tuning $\kappa_1$ while keeping $\kappa_2$ constant.
 
In Fig.~\ref{MF4}(a), for a fixed amplitude ratio of $\delta=3$, we identify two distinct pairs of relative phases that yield maximal forward and backward optimal isolation ratios for each decay-rate ratio $\kappa_1/\kappa_2$, with the exception of the symmetric case, i.e., $\kappa_1/\kappa_2=1$. Moreover, these relative phases exhibit a clear symmetry with respect to $\varphi=0.5\pi$, which is a direct consequence of the $\sin\varphi$ dependence. Turning to Fig.~\ref{MF4}(b), at a fixed phase of $\varphi=0.5\pi$, any given asymmetric decay-rate ratio $\kappa_1/\kappa_2$ ($\kappa_1/\kappa_2 \neq 1$) corresponds to a unique pump-probe amplitude ratio $\delta$ that produces either a peak or a dip in the optimal isolation ratio, in perfect agreement with Eq.~(\ref{ME7}). Furthermore, we note that when the spatial asymmetry between the two probe ports vanishes ($\kappa_1/\kappa_2=1$), the isolation ratio collapses to zero, regardless of $\varphi$ and $\delta$. These observations unambiguously confirm that port asymmetry is the fundamental physical origin of nonreciprocity in our system. Additionally, they suggest that through the judicious design of the probe ports, it is possible to achieve ultra-high isolation ratios under ideal parameter configurations.

\section{Nonreciprocal amplification}

\begin{figure}[hptb]
	\centering
	\includegraphics[width=0.5\textwidth]{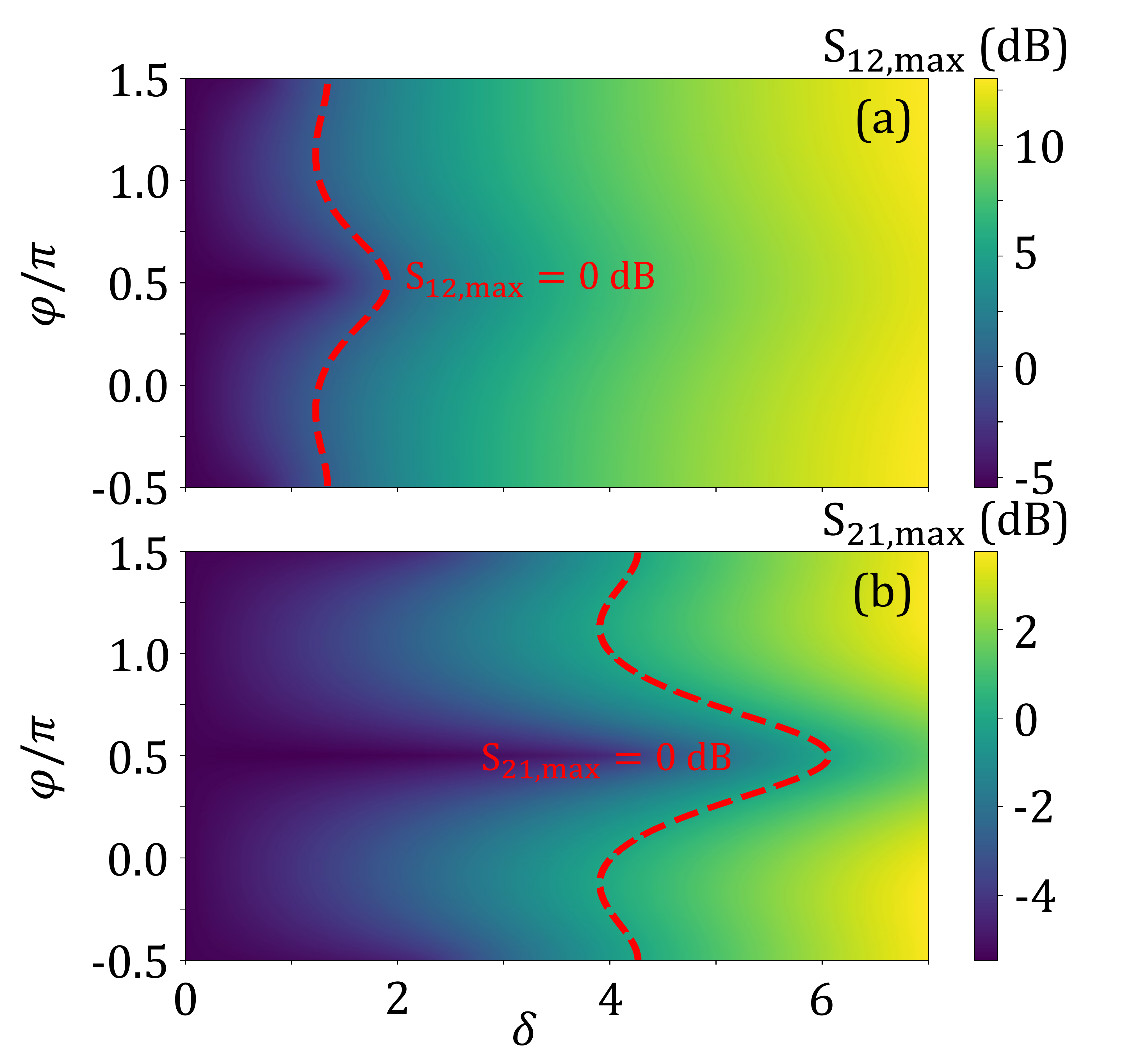}
    \caption{Maxima of transmission spectra and amplification thresholds. (a) $\mathrm{S}_{12,\max}$ and (b) $\mathrm{S}_{21,\max}$ as functions of the relative phase $\varphi$ ranging from $-0.5\pi$ to $1.5\pi$ and the pump-probe amplitude ratio $\delta$ ranging from 0 to 7. The red dashed curves represent the threshold values of $\delta$ for different $\varphi$, where the maxima of transmission spectra reach 0~dB. The regions to the right of the red dashed curves denote the amplification regime, whereas those to the left correspond to the regime without amplification.}
	\label{MF5}
\end{figure}

Signal amplification plays a key role in quantum information processing, motivating the pursuit of high-performance amplifiers~\cite{Sun2025APL}. In the absence of a pump field, the transmission spectra are strictly bounded by the unitary limit (0~dB) and remain inherently reciprocal ($\mathrm{S}_{12} = \mathrm{S}_{21}$) due to energy conservation. This indicates that achieving signal amplification necessitates an external pump to inject additional energy. Given that our scheme already employs such a field to manipulate the transmission spectra and induce nonreciprocity, it is highly compelling to explore whether signal amplification can be concurrently realized within this system. 

As shown in Fig.~\ref{MF3}(c), once the pump field is introduced, reciprocity is broken, and the transmission spectra $\mathrm{S}_{12}$ and $\mathrm{S}_{21}$ are reshaped. Strikingly, despite the destructive interference between the direct and B-to-A pathways, the transmission can surpass 0~dB with a sufficiently large pump-probe amplitude ratio $\delta$, indicating the coherent amplification of the probe signal. To quantify this nonreciprocal amplification effect, we establish the threshold values of $\delta$ required to achieve amplification in the forward and backward directions, denoted as $\delta_{12,\mathrm{th}}(\varphi)$ and $\delta_{21,\mathrm{th}}(\varphi)$, respectively. For instance, based on the parameters utilized in Fig.~\ref{MF3}(c), these thresholds are obtained as

\begin{equation}
    \delta_{12,\mathrm{th}}(0.5\pi)=1.902,
    \delta_{21,\mathrm{th}}(0.5\pi)=6.048\label{ME8}
\end{equation}

Fundamentally, this amplification is induced by the coherent interference between the direct and B-to-A pathways, naturally emerging first at the maxima of the transmission spectra. Therefore, we evaluate the maxima of the transmission spectra, denoted as $\mathrm{S}_{12,\max}$ and $\mathrm{S}_{21,\max}$, to numerically extract these amplification thresholds. As illustrated in Fig.~\ref{MF5}, for any relative phase $\varphi$ within the interval $[-0.5\pi, 1.5\pi]$, there always exist specific thresholds beyond which amplification occurs, as indicated by the red dashed curves. Crucially, these thresholds are distinct, i.e., $\delta_{12,\mathrm{th}}(\varphi) \neq \delta_{21,\mathrm{th}}(\varphi)$. Moreover, even when both transport directions operate within the amplification regime, $\mathrm{S}_{12,\max}$ and $\mathrm{S}_{21,\max}$ remain strictly unequal. This disparity confirms that the amplification in our system is inherently nonreciprocal.

\section{Frequency-tunable nonreciprocity}

\begin{figure}[hptb]
	\centering
	\includegraphics[width=0.5\textwidth]{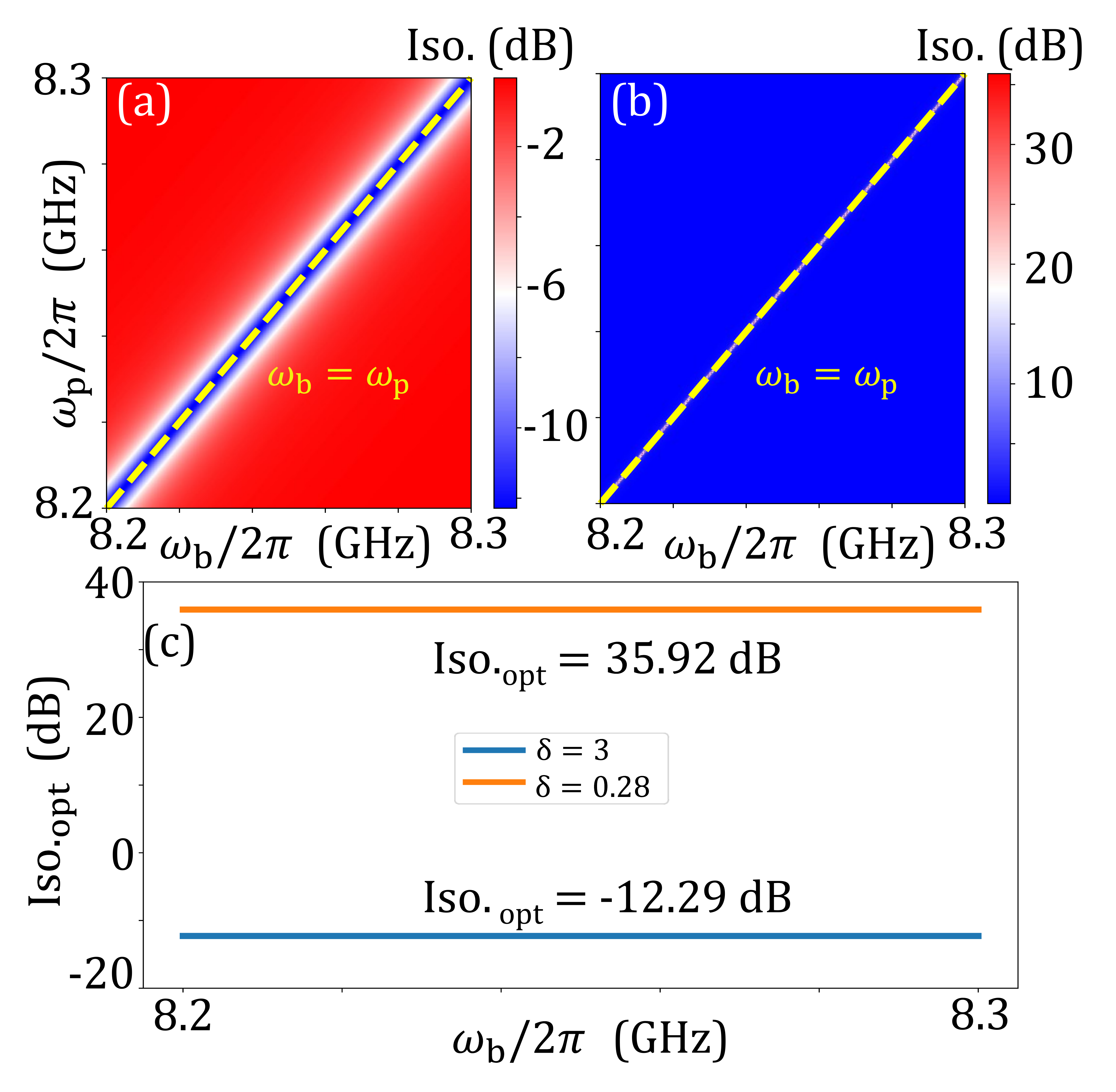}
    \caption{Frequency-tunable isolation performance versus resonator and pump frequencies. The isolation ratio is mapped as a function of both $\omega_\mathrm{b}/2\pi$ and $\omega_\mathrm{p}/2\pi$ ranging from 8.2 to 8.3~GHz for $\varphi=0.5\pi$ at (a) $\delta=3$ and (b) $\delta=0.28$. The yellow dashed lines in (a) and (b) represent $\delta_\mathrm{b}=0$, where the optimal isolation ratio is achieved. (c) The optimal isolation ratios for $\delta=3$ (the blue line) and $\delta=0.28$ (the orange line) versus $\omega_\mathrm{b}/2\pi$ ranging from 8.2 to 8.3~GHz.}
	\label{MF6}
\end{figure}

Although broadband capability is highly desirable for real-world nonreciprocal applications, our scheme currently exhibits a narrow ultra-high isolation bandwidth under the condition $\omega_\mathrm{a} = \omega_\mathrm{b}$, as shown in Figs.~\ref{MF1}(e) and \ref{MF6}(f). This static narrowband nonreciprocity is fundamentally constrained by its fixed resonance frequency, which severely restricts its utility in dynamic or multiplexed systems. A viable approach to circumvent this bottleneck is to introduce a tunable central frequency, shifting the paradigm toward frequency-tunable nonreciprocity~\cite{Barzanjeh2026NP}. As dictated by Eq.~(\ref{ME5}), the isolation ratio is governed solely by the detuning $\delta_\mathrm{b}$. This unique dependence ensures that $\delta_\mathrm{b}$ can remain invariant across a wide range of resonant frequencies $\omega_\mathrm{b}$ by simply adjusting the pump frequency $\omega_\mathrm{p}$ synchronously. Consequently, the independent tunability of $\omega_\mathrm{b}$ and $\omega_\mathrm{p}$ in our system facilitates the realization of robust and frequency-tunable nonreciprocity. In conclusion, exploiting the active tunability of oscillator B provides an effective strategy to shift the nonreciprocal window, thereby circumventing the limitations of a fixed narrow bandwidth.

To explicitly evaluate this frequency-tunable capability, we map the nonreciprocal response across a frequency range from $8.2$ to $8.3$~GHz for both the resonator frequency $\omega_\mathrm{b}/2\pi$ and the pump frequency $\omega_\mathrm{p}/2\pi$. The relative phase is fixed at $\varphi=0.5\pi$, and two distinct amplitude ratios ($\delta = 3$ and $\delta = 0.28$) are examined. As illustrated in Figs.~\ref{MF6}(a) and \ref{MF6}(b), the optimal isolation ratio for any given $\omega_\mathrm{b}$ universally emerges at the resonance condition $\omega_\mathrm{p} = \omega_\mathrm{b}$ (i.e., $\delta_\mathrm{b} = 0$), indicated by the yellow dashed lines. Moreover, Fig.~\ref{MF6}(c) demonstrates that the optimal isolation ratio remains remarkably stable at $-12.29$~dB (for $\delta=3$) and $35.92$~dB (for $\delta=0.28$) as $\omega_\mathrm{b}$ is continuously tuned. These results verify that the isolation performance remains invariant over a wide frequency tuning range for a given pump-probe amplitude ratio. This underscores the advantage of our approach in achieving nonreciprocity with versatile frequency tunability and consistent isolation strength. Finally, while our analysis focuses on a 100~MHz span, this methodology can be readily generalized to even broader bandwidths, as the isolation ratio is governed strictly by the detuning $\delta_\mathrm{b}$ rather than the absolute frequency $\omega_\mathrm{b}$.

\section{Conclusion}
\begin{table*}[htbp]
\centering
\caption{\bf Comparison between this work and Refs.~\cite{Metelmann2015PRX,Fang2017NP,Wang2019PRL,Zhao2020PRAa,Kim2024JoAP,Chen2024APL}.}
\begin{tabular}{|c|c|c|}
\hline
 & This work & Refs.~\cite{Metelmann2015PRX,Fang2017NP,Wang2019PRL,Zhao2020PRAa,Kim2024JoAP,Chen2024APL} \\
\hline
Coupling Constant & Real & Complex \\
\hline
Control Parameters & Relative phase and amplitude & Phase of coupling constant \\
\hline
Experimental Approach & \makecell{Quantum interference\\and\\asymmetric dissipation} & Common dissipative channel \\
\hline
Eigen Mode & Unaffected & Affected \\
\hline
In-situ Reversibe & Yes & No \\
\hline
\end{tabular}
  \label{table1}
\end{table*}
In summary, we have theoretically proposed a general and experimentally feasible scheme to achieve tunable nonreciprocal transmission and amplification within a coherently coupled resonator system in the linear response regime. By modulating the phase and amplitude of the pump field injected into the auxiliary resonator, we can \textit{in situ} control the nonreciprocity of the transmission spectra of the target resonator, including the strength and direction of the isolation ratio. Moreover, we demonstrate that nonreciprocal amplification can be triggered by increasing the pump amplitude beyond a critical threshold for a given phase. Additionally, tuning the frequency of the auxiliary resonator allows nonreciprocity to be extended over a broad frequency range. Fundamentally, the proposed nonreciprocal behavior is rooted in the synergy of asymmetric decay rates and tunable interference, rather than reservoir engineering strategy~\cite{Metelmann2015PRX,Fang2017NP,Wang2019PRL,Zhao2020PRAa,Kim2024JoAP,Chen2024APL}. The primary distinctions are summarized in Table~\ref{table1}. This synergistic mechanism establishes a distinct  paradigm for nonreciprocity. Overall, our approach provides a promising pathway for implementing tunable nonreciprocity across diverse linear, coherently coupled physical systems~\cite{Ranzani2014IOP,Chapman2017PRX,Yang2019PRL,Guo2020PRL,Zhao2020PRAa}, paving the way for practical applications when synergistically integrated with complementary technologies~\cite{Gao2026PLA,Deng2026OL,L12026OC}.

\begin{backmatter}

\bmsection{Funding} This work was partly supported by the Quantum Science and Technology-National Science and Technology Major Project (Grant Nos. 2021ZD0301702, 2024ZD0302000), the National Natural Science Foundation of China (NSFC) (Grant Nos. 12074179, 12205147, 92476115 and 12504579), the Natural Science Foundation of Jiangsu Province (Grant Nos. BK20232002, BK20233001), funded by Basic Research Program of Jiangsu (Grant No. BK20251248), the Natural Science Foundation of Shan-dong Province (Grant No. ZR2023LZH002).

\bmsection{Disclosures} The authors declare no conflicts of interest.

\bmsection{Data availability} Data underlying the results presented in this paper are not publicly available at this time but may be obtained from the authors upon reasonable request.

\end{backmatter}

% Bibliography
\normalem
\bibliography{main}

% Full bibliography added automatically for Optics Letters submissions; the following line will simply be ignored if submitting to other journals.
% Note that this extra page will not count against page length
% \bibliographyfullrefs{sample}

%Manual citation list
%\begin{thebibliography}{1}
%\bibitem{Zhang:14}
%Y.~Zhang, S.~Qiao, L.~Sun, Q.~W. Shi, W.~Huang, %L.~Li, and Z.~Yang,
 % \enquote{Photoinduced active terahertz metamaterials with nanostructured
  %vanadium dioxide film deposited by sol-gel method,} Opt. Express \textbf{22},
  %11070--11078 (2014).
%\end{thebibliography}

% Please include bios and photos of all authors for aop articles
% \ifthenelse{\equal{\journalref}{aop}}{%
% \section*{Author Biographies}
% \begingroup
% \setlength\intextsep{0pt}
% \begin{minipage}[t][6.3cm][t]{1.0\textwidth} % Adjust height [6.3cm] as required for separation of bio photos.
%   \begin{wrapfigure}{L}{0.25\textwidth}
%     \includegraphics[width=0.25\textwidth]{john_smith.eps}
%   \end{wrapfigure}
%   \noindent
%   {\bfseries John Smith} received his BSc (Mathematics) in 2000 from The University of Maryland. His research interests include lasers and optics.
% \end{minipage}
% \begin{minipage}{1.0\textwidth}
%   \begin{wrapfigure}{L}{0.25\textwidth}
%     \includegraphics[width=0.25\textwidth]{alice_smith.eps}
%   \end{wrapfigure}
%   \noindent
%   {\bfseries Alice Smith} also received her BSc (Mathematics) in 2000 from The University of Maryland. Her research interests also include lasers and optics.
% \end{minipage}
% \endgroup
% }{}

\end{document}